\documentclass[aps,prc,amsfonts,amssymb,amsmath,reprint,nofootinbib,twoside,nolongbibliography,floatfix]{revtex4-2}
\usepackage{newtxtext,newtxmath}
\usepackage{notoccite}
\usepackage{graphicx}
\graphicspath{{img/}}
\usepackage{bm}
\usepackage{hyperref}
\usepackage{xcolor}
\newif\ifhighlight \highlightfalse
\definecolor{hlprobe}{RGB}{200,0,120}
\definecolor{hlprobebox}{RGB}{0,140,140}
\ifhighlight
\DeclareRobustCommand{\hlprobe}[1]{\begingroup\hypersetup{linkcolor=hlprobe,citecolor=hlprobe,urlcolor=hlprobe}\color{hlprobe}#1\endgroup}
\DeclareRobustCommand{\hlprobebox}[1]{\begingroup\hypersetup{linkcolor=hlprobebox,citecolor=hlprobebox}\color{hlprobebox}#1\endgroup}
\else
\DeclareRobustCommand{\hlprobe}[1]{#1}
\DeclareRobustCommand{\hlprobebox}[1]{#1}
\fi
\newcommand{\hlminor}[1]{\hlprobe{#1}}\newcommand{\hlmajor}[1]{\hlprobe{#1}}
\newcommand{\hleq}[1]{\hlprobebox{#1}}\newcommand{\hleqr}[1]{\hlprobebox{#1}}
\newcommand{\hlcell}[1]{\hlprobe{#1}}
\DeclareRobustCommand{\hlcap}[1]{\hlprobe{#1}}
\hypersetup{colorlinks=true,linkcolor=blue,urlcolor=blue,
    anchorcolor=blue,citecolor=blue}

\begin{document}

\title{Proton--neutron and quartet correlations in the superallowed
\texorpdfstring{$\alpha$}{alpha} decay of
\texorpdfstring{$^{104}$Te}{104Te} within the multistep shell model}

\author{Shulin Tang}
\affiliation{School of Physics, Nanjing University of Science and Technology, Nanjing 210094, China}

\author{Tao Wan}
\affiliation{School of Physics, Nanjing University of Science and Technology, Nanjing 210094, China}

\author{Yibin Qian}
\email[Contact author: ]{qyibin@njust.edu.cn}
\affiliation{School of Physics, Nanjing University of Science and Technology, Nanjing 210094, China}

\date{\today}

\begin{abstract}
The $\alpha$ decay of $^{104}$Te into doubly magic $^{100}$Sn, recently
established as superallowed, exhibits an $\alpha$-formation probability
about an order of magnitude larger than that of the benchmark emitter
$^{212}$Po, raising the question of which internucleon correlation
is responsible. The candidates include like-nucleon ($nn$, $pp$) and proton--neutron
pair correlations, together with
four-body (quartet) correlations. The multistep shell model is
particularly well suited to addressing this question, as it constructs the parent
state stepwise from like-nucleon pairs, their proton--neutron coupling,
and a Gaussian surface pocket representing quartet correlations. \hlmajor{The established valence interactions are used without modification, the depth of the pocket, common to both nuclei, is adjusted to the measured half-lives, and the center-of-mass recoil is also examined during this process.} Switching \hlminor{the proton--neutron mixing and} the pocket off \hlminor{in turn} isolates \hlminor{their contributions}, and the results
indicate that the stronger proton--neutron correlations at $N\simeq Z$
\hlminor{enhance the} $\alpha$ formation in $^{104}$Te relative to
$^{212}$Po \hlminor{by about a factor of two}, while the surface pocket \hlminor{supplies the strength missing in both nuclei, its relative action depending on the cluster size.}\looseness=-1
\end{abstract}
\maketitle
\setlength{\parindent}{1em}

\textit{Introduction.}---Nucleon correlations shape the low-energy
properties of atomic nuclei, from binding energies and pairing gaps to
collective excitations and the rates of radioactive decay
\cite{Dean2003}. Among them, like-nucleon pairing is by now a
cornerstone of nuclear-structure physics, whereas proton--neutron ($pn$)
pairing remains far less well understood \cite{Frauendorf2014}.
Alpha decay provides a particularly stringent probe of both, since
the emitted $\alpha$ particle is formed dynamically from four valence
nucleons at the nuclear surface, a clusterization process that controls
the decay width but still lacks a fully satisfactory microscopic
many-body description \cite{Qi2019}. Because the exponentially suppressed
barrier penetrability is essentially fixed by the decay energy
\cite{Gamow1928,Qi2009}, the structural information carried by the
$\alpha$-decay width resides in the $\alpha$-formation amplitude
\cite{Lovas1998,Andreyev2013}. Measured half-lives thereby probe the
correlations among the two protons and two neutrons that assemble into
the cluster, most notably the $pn$ interaction that binds the two pairs
together.

Above doubly magic $^{208}$Pb, the near-complete low-spin
spectroscopy of $^{210}$Bi provides a direct benchmark of the effective
$pn$ force outside the core \cite{Cieplicka2016}, and enhanced $E1$
decays in $^{212}$Po reveal $\alpha+{}^{208}$Pb cluster states in which
the valence protons and neutrons act coherently \cite{Astier2010}.
Moreover, systematic analyses
of $\alpha$-preformation factors across heavy nuclei have
traced their variation to the underlying $pn$ correlations, from the
shell-dependent preformation systematics \cite{ZhangRoyer2008,Deng2022}
to the abnormal $\alpha$-clustering strength of the lightest uranium
isotopes attributed to the strong monopole $pn$ interaction
\cite{Zhang2021}. The region around the heaviest self-conjugate doubly
magic nucleus $^{100}$Sn, in which protons and neutrons occupy identical
orbitals, provides even more favorable conditions for such
correlations, as evidenced by the strongly coupled, spin-aligned
isoscalar $pn$ pair phase reported in the $N=Z$ nuclei $^{92}$Pd and
$^{88}$Ru \cite{Cederwall2011,Cederwall2020}. The core itself
points in the same direction: the superallowed Gamow--Teller decay
of $^{100}$Sn carries the largest Gamow--Teller strength measured to date
in allowed nuclear $\beta$ decay \cite{Hinke2012}. Most recently,
the measurement of the $^{104}\mathrm{Te}\to{}^{100}\mathrm{Sn}+\alpha$
decay \cite{Cox2026} has supplied the long-sought experimental data,
$Q_\alpha=5.23(9)$~MeV and $T_{1/2}=7.2\,(^{+2.3}_{-1.5})$~ns,
establishing an $\alpha$-formation probability roughly an order of
magnitude larger than in $^{212}$Po and thereby confirming the
``superallowed'' character anticipated for this region
\cite{Macfarlane1965,Auranen2018}. With a Fermi surface markedly
different from that of the trans-lead emitters, $^{104}$Te therefore offers an
ideal testing ground for how shell structure, pairing, and $pn$
correlations combine to form an $\alpha$ cluster at the nuclear surface.

From the outset, the anticipated enhancement was linked to the fact that the
valence protons and neutrons occupy the same single-particle level, the
\hlminor{\mbox{$0g_{7/2}$}} orbital, whose complete spatial overlap should favor
$\alpha$ clustering \cite{Macfarlane1965}. This picture has since been
recast in terms of an enhanced $pn$ interaction between the valence
nucleons \cite{Auranen2018,Cox2026}.
Microscopic calculations, however, present a more complex picture. Already
for $^{212}$Po the shell model underestimates the absolute decay width
by orders of magnitude \cite{Varga1992}, and even multistep
calculations with the $pn$ correlations fully included leave a comparable
deficit for the superallowed transitions \cite{Patial2016}. The missing strength thus suggests a role for four-body
(quartet) correlations beyond pairing, which can be represented compactly
by an attractive Gaussian pocket potential at the nuclear surface
\cite{Delion2013}. \hlmajor{Very recently, quartet states
have been applied to the structure of the nuclei above \mbox{$^{100}$}Sn and \mbox{$^{132}$}Sn}
\cite{Pencu2026}.

Here, the multistep shell model (MSM) offers a natural framework for
disentangling these correlation effects, since its construction mirrors
the correlation hierarchy at issue. The parent state is assembled
stepwise from like-nucleon pairs, their $pn$ coupling, and finally the
surface pocket representing the quartet correlation. In this work, the pocket
correction is propagated directly into the $\alpha$-formation
amplitude, so that it enters the decay observables themselves rather
than serving only as a modification of the mean field. Moreover, the
stepwise construction
allows the pocket to be switched off independently of the other
ingredients, turning the attribution question into a controlled
numerical experiment. By combining the new $^{104}$Te data with this framework, the present
work aims to identify the respective contributions of the $pn$ and
quartet correlations to the superallowed $\alpha$ decay.

\textit{Theoretical framework.}---The MSM solves the shell-model problem
in a basis of correlated pairs \cite{Liotta1982}. Because the like-nucleon interactions are
diagonalized exactly in the pairing step, the proton and neutron pair
blocks are coupled solely through the $pn$ interaction, and these pairs are
precisely the building blocks of the $\alpha$~particle, so that the same
structure enters the formation amplitude without any change of
representation \cite{Patial2016}.

The single-particle wave functions are generated by
a Woods--Saxon (WS) potential with a spin--orbit term, the Coulomb
potential for protons, and a Gaussian surface pocket \cite{Delion2013},
\begin{align}
V_\tau(r) &= V_{\rm WS}(r)+V_{\rm SO}(r)\,\bm{\ell}\cdot\bm{s}
+\delta_{\tau p}V_{\rm C}(r)
\nonumber\\
&\quad \hleq{- V_\tau\, e^{-(r-R_s)^2/\sigma^2}},
\label{eq:pocket}
\end{align}
where \hlminor{\mbox{$\tau=p,n$} and positive \mbox{$V_\tau$} denotes an attractive pocket. The WS and spin--orbit terms are taken with the universal parameter set \cite{Cwiok1987}, the central depth being adjusted to the
centroid of the empirical valence single-particle energies. The pocket, an effective representation of the quartet correlation \cite{Delion2013,Baran2016}, is centered at the touching radius
\mbox{$R_s=1.2\,(A_{\rm d}^{1/3}+4^{1/3})$}~fm of the daughter (mass number \mbox{$A_{\rm d}$}, charge number \mbox{$Z_{\rm d}$}) and the \mbox{$\alpha$} particle \cite{Qi2009,Delion2013}, which is 7.47~fm for \mbox{$^{104}$}Te and 9.01~fm for \mbox{$^{212}$}Po, and has the width \mbox{$\sigma=1$}~fm. The
neutron depth is tied to the proton depth by \mbox{$V_n=V_p-Z_{\rm d}e^2/R_s$} \cite{Delion2013}.} \hlmajor{The proton depth \mbox{$V_p$}, common to both nuclei, is adjusted to the decay data.} Because the Moshinsky transformations underlying the
formation amplitude are analytic only in a harmonic-oscillator (HO)
basis, \hlminor{the potential of Eq.~(\ref{eq:pocket}) is diagonalized for each \mbox{$\ell j$} in the HO basis with \mbox{$2n+\ell\le15$}, which gives each orbital as}
$|\psi^{\rm WS}\rangle=\sum_{n} c_n\,|n\ell j;{\rm HO}\rangle$.
\hlminor{In this scheme the pocket enters only through these expansion
coefficients, that is, through the radial shape of the valence orbitals
at the surface, while the single-particle energies of the shell-model
Hamiltonian are kept at their empirical values.}

The correlated $0^+$ ground state is built
stepwise. First, like-nucleon pairs are formed with well-established valence
interactions, sn100pn for the $^{100}$Sn region
\cite{Brown2005} and Kuo--Herling (KHPE) for the
$^{208}$Pb region \cite{Herling1972,Warburton1991}. \hlminor{The valence space of \mbox{$^{104}$}Te is the
complete \mbox{$Z,N=50$--$82$} shell
(\mbox{$0g_{7/2}$}, \mbox{$1d_{5/2}$}, \mbox{$1d_{3/2}$}, \mbox{$2s_{1/2}$},
\mbox{$0h_{11/2}$}), and that of \mbox{$^{212}$}Po the \mbox{$Z=82$--$126$} proton shell
(\mbox{$0h_{9/2}$}, \mbox{$1f_{7/2}$}, \mbox{$1f_{5/2}$}, \mbox{$2p_{3/2}$}, \mbox{$2p_{1/2}$},
\mbox{$0i_{13/2}$}) and the \mbox{$N=126$--$184$} neutron shell (\mbox{$1g_{9/2}$}, \mbox{$0i_{11/2}$},
\mbox{$1g_{7/2}$}, \mbox{$2d_{5/2}$}, \mbox{$2d_{3/2}$}, \mbox{$3s_{1/2}$}, \mbox{$0j_{15/2}$}).} \hlminor{The single-particle
energies are those of Ref.~\cite{Patial2016} for the \mbox{$^{100}$}Sn region, the same for protons and neutrons,
and those of Ref.~\cite{Warburton1991} for the \mbox{$^{208}$}Pb region.} The pair states are obtained by diagonalizing $H_{pp}$ and
$H_{nn}$ in the full two-particle space
\cite{Liotta1982,Patial2016},
\begin{equation}
|pp,J_k\rangle=\sum_{i\le j} Y(ij;J_k)\,[c^\dagger_i c^\dagger_j]^{J_k}|0\rangle ,
\label{eq:pair}
\end{equation}
and correspondingly for $|nn,J_k\rangle$, where $Y(ij;J_k)$ are the pair
amplitudes. The four-body basis
consists of all pair products
$|pp,J_k\rangle\otimes|nn,J_k\rangle$ coupled to
$J^\pi=0^+$, with $k$ labeling the common pair angular
momentum $J_k$ together with the eigenstate label of each pair. This
basis is complete, since the Pauli principle does not act between
protons and neutrons \cite{Patial2016}.

Second, the residual $pn$ interaction
couples the proton and neutron pairs. \hlmajor{The \mbox{$pn$} matrix elements of the sn100pn and KHPE
interactions are used as they stand,}
\begin{equation}
\hleqr{H_{\rm MSM}=H_{pp}+H_{nn}+V_{pn}} .
\label{eq:hmsm}
\end{equation}
\hlmajor{All pair states generated by the valence space are retained, and the
ground state obtained from the diagonalization of Eq.~(\ref{eq:hmsm}) is}
\begin{equation}
|{\rm gs}\rangle=\sum_k X_k\,|pp,J_k\rangle\otimes|nn,J_k\rangle ,
\label{eq:gs}
\end{equation}
where the amplitudes $X_k$ carry the configuration mixing
induced by the $pn$ interaction. \hlminor{The probability of the product of the two lowest \mbox{$0^+$} pairs
is} $X_{00}=|X_0|^2$, and the $pn$ correlation
energy is $E^{pn}_{\rm corr}=E_{\rm gs}-(E^{\rm gs}_{pp}+E^{\rm gs}_{nn})$
\cite{Patial2016}. \hlminor{One can switch the \mbox{$pn$} mixing off by retaining only this product of the two lowest pairs, namely, by setting \mbox{$X_{00}=1$}.}

The $\alpha$-formation amplitude is obtained by projecting the ground state onto an
$\alpha$ particle whose center of mass (c.m.) moves relative to the daughter,
by two successive Moshinsky transformations
\cite{Patial2016,Lovas1998}. The first maps each like-nucleon pair
onto one half of the internal $(0s)^4$ structure of the $\alpha$
particle \hlminor{and defines the coefficient \mbox{$T(J_k,N_\pi)$}, with}
$N_\pi$ the principal quantum
number of the pair c.m. motion. Each WS+pocket orbital enters through its HO
expansion, so that $T$
acquires a double sum over the HO components weighted by
$c_{n_i}c_{n_j}$, through which the pocket-induced
modification of the radial wave functions propagates into the
formation amplitude. The second transformation combines the
two pairs,
\begin{align}
F_{N_\alpha}=\sum_k X_k \!\!\sum_{N^{pp}_\pi,N^{nn}_\pi}\!\!
& T_{pp}(J_k,N^{pp}_\pi)\, T_{nn}(J_k,N^{nn}_\pi)\nonumber\\
&\times\langle N^{pp}_\pi J_k;N^{nn}_\pi J_k\,|\,N_\alpha 0;0\rangle ,
\label{eq:fna}
\end{align}
\hlmajor{where the bracket recouples the two pair c.m. motions into the HO motion of the
\mbox{$\alpha$} particle relative to the daughter with \mbox{$N_\alpha$} radial nodes. Only
components with \mbox{$N_\alpha\ge N_{\min}$} are retained, where \mbox{$N_{\min}=8$} for \mbox{$^{104}$}Te and 11 for
\mbox{$^{212}$}Po is the lowest value compatible with the Pauli principle (Wildermuth condition).
The intrinsic \mbox{$(0s)^4$} state carries the oscillator
parameter \mbox{$\nu$} of the parent (\mbox{$\hbar\omega=41/A^{1/3}$}~MeV)
\cite{Patial2016}.}

\hlmajor{The decay width follows from the \mbox{$R$}-matrix expression
\cite{LaneThomas1958,Rasmussen1959}}
\begin{equation}
\hleqr{\Gamma_\alpha(R)=2P(R)\,\gamma^2(R),\qquad
\gamma^2(R)=\frac{\hbar^2R}{2\mu}\,F^2(R)} ,
\label{eq:width}
\end{equation}
\hlmajor{where \mbox{$F(R)$} is the formation amplitude at the distance \mbox{$R$}, \mbox{$\mu$} the reduced mass, and
\mbox{$P(R)=kR/[F_0^2(kR)+G_0^2(kR)]$} the Coulomb penetrability, with \mbox{$F_0$} and \mbox{$G_0$} the regular and irregular Coulomb functions and \mbox{$k=\sqrt{2\mu Q_\alpha}/\hbar$}. The amplitude is not divided by its norm, which would remove the formation probability \mbox{$\sum_{N_\alpha}F_{N_\alpha}^2$} from the width. Since the
Gaussian decay of the oscillator functions is unphysical in the barrier region, the radial function attached to each
\mbox{$N_\alpha$} is the quasistationary state \mbox{$\varphi_{N_\alpha}(R)$} with
\mbox{$N_\alpha$} nodes of a WS plus Coulomb potential between the \mbox{$\alpha$} particle and the daughter, whose depth
is adjusted so that the state lies at the decay
energy \cite{Patial2016}. Each \mbox{$\varphi_{N_\alpha}$} is continued beyond \mbox{$R$} by the outgoing Coulomb wave \mbox{$G_0+iF_0$}. These functions are each
normalized to unity inside \mbox{$R$} as basis functions. The formation amplitude then reads}
\begin{equation}
\hleqr{F(R)=\sum_{N_\alpha\ge N_{\min}}F_{N_\alpha}\,\varphi_{N_\alpha}(R)} .
\label{eq:splice}
\end{equation}
\hlmajor{The radius of the potential, \mbox{$1.40\,A_{\rm d}^{1/3}$}~fm, is that of the global optical potential of Ref.~\cite{McFadden1966}. The diffuseness governs the slope of the potential at the surface and thereby the absolute scale of the widths. However, optical potentials, which are determined from elastic scattering well above the decay energies, do not constrain it there, and they give values ranging from 0.52~fm \cite{McFadden1966} to 0.77--0.80~fm \cite{Nolte1987}. The value of 0.75~fm, near the upper end of this range, is adopted to reproduce, together with a pocket depth common to both nuclei, the measured half-lives of both. With these
radial functions the width is, as required of a physical result, independent of the matching radius \mbox{$R$}, provided
that \mbox{$R$} lies outside the range of the nuclear \mbox{$\alpha$}--daughter interaction \cite{LaneThomas1958,Lovas1998}.
The present results are obtained at
\mbox{$R=15$}~fm, where this condition is fulfilled for both nuclei, and \mbox{$T_{1/2}=\hbar\ln2/\Gamma_\alpha$}.}

\hlmajor{Earlier shell-model treatments of \mbox{$\alpha$} formation addressed two further effects: the c.m. motion of the wave functions \cite{Ichimura1973,Tonozuka1979} and an \mbox{$\alpha$} size parameter differing from that of the parent \cite{Ichimura1973,Tonozuka1979,Delion2013,Baran2016}. To assess the sensitivity of the results to these effects, both effects are evaluated here at fixed parameters. The first concerns the c.m. recoil. The orbitals refer to the fixed center of the mean field, whereas \mbox{$F(R)$} depends on the c.m. distance between the \mbox{$\alpha$} particle and the daughter. For oscillator wave functions free of spurious c.m. excitation the two descriptions are related in closed form \cite{Ichimura1973,Tonozuka1979}, which for the present \mbox{$L=0$} transitions gives}
\begin{equation}
\hleqr{F_{N_\alpha}\rightarrow\Bigl(\frac{A}{A-4}\Bigr)^{N_\alpha}F_{N_\alpha}} ,
\label{eq:recoil}
\end{equation}
\hlmajor{with \mbox{$A$} the mass number of the parent. The second concerns the size of the cluster. According to Eq.~(\ref{eq:fna}), which employs the oscillator parameter of the parent nucleus, the calculated root-mean-square (rms) radii of the \mbox{$\alpha$} cluster are 2.31~fm in \mbox{$^{104}$}Te and 2.60~fm in \mbox{$^{212}$}Po, both considerably larger than that of a free \mbox{$\alpha$} particle. As a limiting case, the intrinsic state of the free particle is used instead, with the commonly used size parameter \mbox{$\nu_\alpha=0.5$}~fm\mbox{$^{-2}$} \cite{Mang1960,Baran2016} (rms radius 1.50~fm), expanded in the oscillator basis of the parent.}

\textit{Results and discussion.}---The calculations adopt for $^{104}$Te
the newly measured properties of its superallowed decay,
$Q_\alpha=5.23(9)$~MeV and $T^{\rm exp}_{1/2}=7.2\,(^{+2.3}_{-1.5})$~ns
\cite{Cox2026}, and for the benchmark emitter $^{212}$Po the
corresponding evaluated values, $Q_\alpha=8.954$~MeV and
\hlminor{\mbox{$T^{\rm exp}_{1/2}=2.99\times10^{-7}$}~s} \cite{AME2020,NUBASE2020}.
Within this framework, no strength in the like-nucleon \hlminor{or \mbox{$pn$}} sector is
adjusted to the decay observables. \hlminor{Both are} fixed by the established
valence interactions\hlminor{, and the former} is tested against the measured
two-particle spectra \hlminor{in the following discussion}. The
\hlmajor{pocket depth of Eq.~(\ref{eq:pocket}) is treated as an effective quantity, fixed once
for both nuclei and constrained by their two measured
half-lives. Its value, \mbox{$V_p=29$}~MeV, is discussed in detail after the individual
interactions have been examined.}

Table~\ref{tab:central} presents the calculated decay properties and
ground-state quantities of $^{104}$Te and $^{212}$Po. The first row
gives the calculated half-life, the second its ratio to the measured
value, the third the reduced width \hlminor{\mbox{$\delta^2$} \cite{Rasmussen1959}}, and the fourth and fifth
the ground-state purity $X_{00}$ and the $pn$ correlation energy
$E^{pn}_{\rm corr}$.
\begin{table}[tb]
\caption{Calculated decay properties and ground-state quantities of
$^{104}$Te and $^{212}$Po\hlminor{ for \mbox{$V_p=29$}~MeV}. Uncertainties
\hlminor{for \mbox{$^{104}$}Te} propagate the experimental errors on $Q_\alpha$ and $T^{\rm exp}_{1/2}$
through the full calculation. \hlcap{The last two rows include the recoil factor of Eq.~(\ref{eq:recoil}) or the free-size cluster, at the same parameters.}}
\label{tab:central}
\setlength{\tabcolsep}{3pt}
\footnotesize
\begin{ruledtabular}
\begin{tabular}{lcc}
 & $^{104}$Te & $^{212}$Po \\
\hline
$T_{1/2}$ (calc.) & \hlcell{$7.26$~ns} & \hlcell{$3.18\times10^{-7}$~s} \\
$T_{1/2}/T^{\rm exp}_{1/2}$ & \hlcell{$1.01\,(^{+1.04}_{-0.55})$} & \hlcell{$1.06$} \\
\hlcell{$\delta^2$ (MeV)} & \hlcell{$0.813$} & \hlcell{$0.0664$} \\
$X_{00}$ & \hlcell{$0.396$} & \hlcell{$0.832$} \\
$E^{pn}_{\rm corr}$ (MeV) & \hlcell{$-3.556$} & \hlcell{$-1.359$} \\
\hline
\hlcell{$T_{1/2}/T^{\rm exp}_{1/2}$ with recoil factor} & \hlcell{$0.47$} & \hlcell{$0.64$} \\
\hlcell{$T_{1/2}/T^{\rm exp}_{1/2}$ with free-size cluster} & \hlcell{$1.64$} & \hlcell{$0.54$} \\
\end{tabular}
\end{ruledtabular}
\end{table}

\begin{figure}[tb]
\includegraphics[width=\columnwidth]{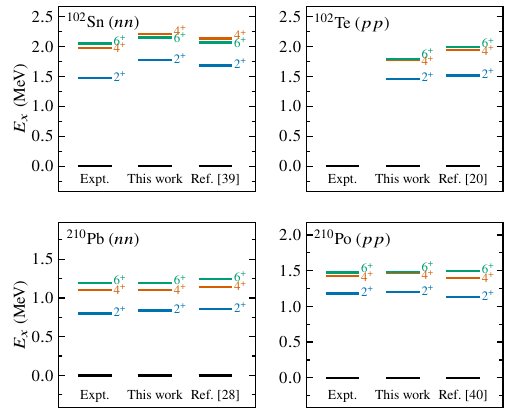}
\caption{Yrast excitation energies of $^{102}$Sn and $^{102}$Te above the
$^{100}$Sn core and of $^{210}$Pb and $^{210}$Po above the $^{208}$Pb core.
The calculated
levels (This work) are obtained with the sn100pn interaction in the
$^{100}$Sn region and the KHPE interaction in the $^{208}$Pb region, and the
Ref.\ columns show the independent calculations of
Ref.~\cite{Trivedi2012} for $^{102}$Sn, Ref.~\cite{Patial2016} for
$^{102}$Te, Ref.~\cite{Warburton1991} for $^{210}$Pb, and
Ref.~\cite{Coraggio1999} for $^{210}$Po. Experimental levels are taken
from Refs.~\cite{Lipoglavsek1998,Trivedi2012} for $^{102}$Sn, from
Ref.~\cite{Nickel2025} for $^{210}$Pb, and from Ref.~\cite{Coraggio1999}
for $^{210}$Po, with unmeasured states omitted.}
\label{fig:pairbench}
\end{figure}

As a first step, the like-nucleon sector is examined against the measured
two-particle spectra of both regions \hlminor{(Fig.~\ref{fig:pairbench})}. \hlminor{The measured yrast \mbox{$2^+$}, \mbox{$4^+$}, and \mbox{$6^+$} energies of
\mbox{$^{210}$}Pb and \mbox{$^{210}$}Po are reproduced to within \mbox{$40$}~keV}, and for $^{210}$Pb the present energies
coincide with the independent calculation of Ref.~\cite{Nickel2025}
performed with the same interaction in the same valence space. \hlminor{For
\mbox{$^{102}$}Sn the calculated energies of 1.77, 2.20, and 2.15~MeV lie above the measured ones by 0.30,
0.24, and 0.10~MeV, which may be due to the single-particle energies adopted from
Ref.~\cite{Patial2016}.} No
excited state of $^{102}$Te has been measured so far, and the present yrast
energies of this nucleus lie somewhat below those of
Ref.~\cite{Patial2016}, which were obtained with a different interaction. The
like-nucleon pairs above \hlminor{the \mbox{$^{208}$}Pb core are thus well described and those above the \mbox{$^{100}$}Sn core reasonably so}, and the
like-nucleon sector is unlikely to be the origin of any deficiency in
the calculated widths.

The second step introduces the $pn$ interaction, whose strength in each
region is quantified by the configuration mixing it induces in the ground
state.
In the present calculation, the $^{104}$Te ground state contains \hlminor{a
60\% (\mbox{$X_{00}=0.396$}) admixture of configurations other than the product of the lowest \mbox{$0^+$} pairs}, which originates microscopically from the
near-degeneracy of the \hlminor{\mbox{$0g_{7/2}$}} and \hlminor{\mbox{$1d_{5/2}$}} orbitals characteristic of
the $^{100}$Sn region\hlminor{ and from protons and neutrons occupying the same orbitals}, compared with \hlminor{17\% (\mbox{$X_{00}=0.832$})} for $^{212}$Po. The $pn$ correlation energies of
Table~\ref{tab:central} show the same contrast, with the binding gained
from the $pn$ interaction being \hlminor{2.6 times} larger in the
$N\simeq Z$ system.
\hlminor{The effect on the decay is obtained by switching
the \mbox{$pn$} mixing off, that is, by setting \mbox{$X_{00}=1$} for both \mbox{$^{104}$}Te and \mbox{$^{212}$}Po. The widths then
decrease by a factor of 9.2 for \mbox{$^{104}$}Te and of 4.9 for \mbox{$^{212}$}Po (9.8 and 5.4 without the pocket),
and the half-lives exceed the measured ones by factors of 9.3 and 5.3. The \mbox{$pn$} mixing thus enhances the formation in the \mbox{$N\simeq Z$}
nucleus about twice as strongly as in \mbox{$^{212}$}Po.}
\hlmajor{Furthermore, with the interactions unchanged, the ratio of the two \mbox{$pn$} factors was calculated with the pocket for 1000 random sets of the potential parameters, for both the shell-size and the free-size cluster. The ranges are \mbox{$1.24<r_0<1.30$}~fm for the WS radius parameter of protons \cite{Schwierz2007}, \mbox{$1.20<r_\alpha<1.40$}~fm for that of the \mbox{$\alpha$}--daughter potential \cite{McFadden1966,Nolte1987}, and \mbox{$0.55<a<0.80$}~fm for the diffusenesses of both potentials. Notably, the ratio of the \mbox{$pn$} factors lies between 1.7 and 1.9 in all samples.}
\hlminor{The stronger \mbox{$pn$} enhancement at \mbox{$N\simeq Z$} is thus a robust result of the present approach, insensitive to the radius and diffuseness of the potentials and to the cluster size, and it reflects the valence structure of the two nuclei rather than the details of the radial functions.}

The stronger mixing and the larger correlation energy found at $N\simeq Z$
are consistent with the empirical evidence for enhanced $pn$ correlations there. Double binding-energy
differences \hlminor{show} anomalously large
average $pn$ interaction strengths \hlminor{for} $N=Z$ nuclei,
\hlminor{attributed} primarily to the $T=0$ component \cite{Brenner1990}, \hlminor{as is the Wigner cusp \cite{Satula1997}. The spin-aligned \mbox{$pn$} coupling in \mbox{$^{92}$}Pd and \mbox{$^{88}$}Ru
\cite{Cederwall2011,Cederwall2020} and the superallowed Gamow--Teller decay of \mbox{$^{100}$}Sn
\cite{Hinke2012} point in the same direction.}
On the trans-lead side, the same \hlminor{systematics yield far smaller \mbox{$pn$} interaction energies} \cite{Brenner1990,Cakirli2005}, and the
closely spaced \hlminor{\mbox{$\pi 0h_{9/2}\otimes\nu 1g_{9/2}$}} multiplet of $^{210}$Bi
is consistent with a weak residual $pn$ force
\cite{Cieplicka2016}, \hlminor{attributed}
to valence protons and neutrons moving in major shells of different
parity with small \hlminor{overlaps} \cite{Patial2016}. No measurement available to date probes the $pn$ interaction strength in or around
$^{104}$Te itself, \hlminor{and the evidence} therefore indicates the direction of the effect rather
than its magnitude.

The third and final step isolates the remaining correlation by comparing
the decay properties of both nuclei calculated with and without the
surface pocket of Eq.~(\ref{eq:pocket}) under the same treatment of the
$pn$ interaction. The resulting pocket enhancement factor,
\begin{equation}
\frac{\Gamma(\text{with pocket})}{\Gamma(\text{no pocket})}
=\hleq{8.8}\ (^{104}\mathrm{Te}),\qquad \hleq{4.0}\ (^{212}\mathrm{Po}),
\label{eq:onoff}
\end{equation}
shows that the surface pocket enhances the decay widths of both nuclei. In the absence of the pocket, the half-life ratio
$T_{1/2}/T^{\rm exp}_{1/2}$ of Table~\ref{tab:central} rises from \hlminor{1.01
to 8.8} for $^{104}$Te, while that of $^{212}$Po increases from \hlminor{1.06
to 4.2}.
The $pn$
correlation alone therefore does not account for the \hlminor{measured rates of either nucleus}, and the surface pocket supplies the missing absolute strength.
\hlminor{The pocket acts more strongly in
\mbox{$^{104}$}Te by a factor of 2.2, and it enhances the widths of both nuclei for both cluster sizes. This difference may be attributed to the pocket acting mainly by aligning the phases of the oscillator components at the surface, which, without it, cancel each other more strongly in \mbox{$^{104}$}Te.} This behavior is consistent with a quartet-type correlation localized
at the nuclear surface \cite{Delion2013,Baran2016}, although it does not
by itself distinguish that interpretation from other surface-localized
mechanisms of $\alpha$~formation, such as the quartetting picture in
which the cluster emerges in the low-density surface region
\cite{Ropke2014,Xu2016}.

\setlength{\dbltextfloatsep}{16pt}
\begin{figure*}[tb]
\begin{minipage}[t]{0.48\textwidth}
\vspace{0pt}\includegraphics[width=\linewidth]{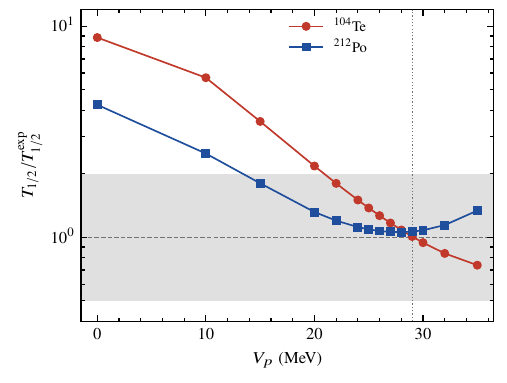}
\caption{\hlcap{Ratio of the calculated to the measured half-life as a function of the
proton pocket depth $V_p$. The vertical line marks the adopted
value $V_p=29$~MeV and the shaded band a factor of two around unity.}}
\label{fig:vp}
\end{minipage}\hfill
\begin{minipage}[t]{0.48\textwidth}
\vspace{0pt}\includegraphics[width=\linewidth]{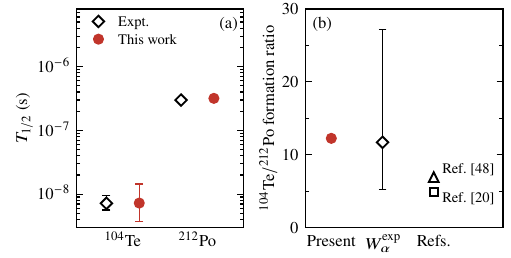}
\caption{Panel (a) shows the \hlminor{calculated and measured} $\alpha$-decay half-lives of $^{104}$Te
and $^{212}$Po. Panel (b) shows the
$^{104}$Te/$^{212}$Po formation-probability ratio. The calculated point
is \hlminor{the reduced-width ratio \mbox{$W_\alpha=12.2$} defined in the text}. \hlminor{Other calculations give} 4.85
\hlminor{(multistep shell model}~\cite{Patial2016}\hlminor{) and} 6.92
\hlminor{(quartetting wave function}~\cite{Yang2020}\hlminor{).} The experimental point is the
Rasmussen-convention ratio \hlminor{\mbox{$W_{\alpha}^{\rm exp}=11.7\,(^{+15.5}_{-6.5})$}}~\cite{Cox2026}.}
\label{fig:main}
\end{minipage}
\end{figure*}

\hlmajor{As shown in Fig.~\ref{fig:vp}, the pocket depth is determined through a systematic scan of \mbox{$V_p$}, as no independent constraint on its value is available \cite{Delion2013}. The ratio \mbox{$T_{1/2}/T^{\rm exp}_{1/2}$} of \mbox{$^{104}$}Te decreases smoothly with increasing
depth, whereas that of \mbox{$^{212}$}Po passes through a shallow minimum of 1.06 near 28~MeV and changes by less than 9\% between 24 and 32~MeV. Over this interval the \mbox{$^{104}$}Te ratio is compatible with unity within its uncertainty (Table~\ref{tab:central}), and \mbox{$W_\alpha$} varies from 8.6 to 15.8, within the experimental range. The adopted depth of 29~MeV is the one at which the larger of the two ratios is smallest, and it lies within the range of about 27--40~MeV obtained in Ref.~\cite{Delion2013} from fits to individual emitters. In the present approach the pocket acts on the formation amplitude only, as an effective representation of the surface correlation, and its depth is best understood together with the adopted radial functions.}

The calculated half-lives and the formation-probability ratio are
compared with experiment in Fig.~\ref{fig:main}.
\hlmajor{The ratio is formed from the reduced width
\mbox{$\delta^2=h\Gamma_\alpha/(\hbar P_{\rm R})$} of Ref.~\cite{Rasmussen1959},
where \mbox{$P_{\rm R}$} is the semiclassical penetrability used
in the analysis of the data \cite{Cox2026}, so that the
calculated ratio
\mbox{$W_\alpha=\delta^2(^{104}\mathrm{Te})/\delta^2(^{212}\mathrm{Po})$} and its experimental counterpart \mbox{$W_\alpha^{\rm exp}$} refer to
the same convention.}
The calculated formation-probability ratio is
\hlmajor{\mbox{$W_\alpha=12.2$}, compared with \mbox{$W_\alpha^{\rm exp}=11.7\,(^{+15.5}_{-6.5})$}.} The reduced width measures the
probability of finding a preformed~$\alpha$ particle at the nuclear
surface, so that the ratio compares the formation of the cluster in the
two nuclei with the Coulomb barrier already accounted for by the
penetrability.
\hlminor{When only the like-nucleon correlations are included, \mbox{$W_\alpha$} is
3.0. The \mbox{$pn$} mixing alone raises it to 5.6 and the pocket alone to 6.6, and both together give 12.2. The \mbox{$pn$} mixing thus increases \mbox{$W_\alpha$} by a factor of 1.8--1.9 with or without the pocket, and the pocket increases it by a factor of 2.2.} The \hlminor{part of the enhancement that is due to the \mbox{$pn$} mixing} can be traced to the structure of
the $^{100}$Sn core, above which the two protons and the two neutrons
occupy the same \hlminor{\mbox{$0g_{7/2}$}} and \hlminor{\mbox{$1d_{5/2}$}} orbitals with a large spatial
overlap. In~$^{212}$Po, by contrast, the valence protons and neutrons
occupy the \hlminor{\mbox{$0h_{9/2}$}} and \hlminor{\mbox{$1g_{9/2}$}} orbitals of opposite parity and
different radial extent \cite{Patial2016}. In the present description this
difference appears as the stronger $pn$ configuration mixing and the
larger correlation energy found at $N\simeq Z$.\looseness=-1

\hlmajor{The influence of the recoil factor and of the free-size cluster on the results is shown in the last two rows of Table~\ref{tab:central}. With the recoil factor of Eq.~(\ref{eq:recoil}) the widths increase by factors of 2.1 and 1.7, the half-life ratios become 0.47 and 0.64, and \mbox{$W_\alpha=15.8$}, within the experimental range. The correction is larger for the lighter system. As for the size of the cluster, the cluster built from the valence orbitals has rms radii of 2.31 and 2.60~fm in \mbox{$^{104}$}Te and \mbox{$^{212}$}Po, whereas the \mbox{$\alpha$} particle is emitted with its free rms radius of 1.50~fm. The free-size cluster is therefore examined as a limiting case. In this case, the compact intrinsic state is no longer a pure \mbox{$(0s)^4$} configuration in the oscillator basis of the parent but contains excitations of the relative motion. Each excitation takes oscillator quanta from the c.m. motion, and the retained components with \mbox{$N_\alpha\ge N_{\min}$} consequently draw on the higher oscillator components of the valence orbitals. As a result, the half-life ratios become 1.64 and 0.54 and \mbox{$W_\alpha=3.8$}. The free-size cluster is the same compact object in both nuclei. Without the pocket both half-lives are longer than for the shell-size cluster. The decrease of the \mbox{$^{212}$}Po ratio to 0.54 is thus due to the pocket. The \mbox{$pn$} mixing still acts more strongly in \mbox{$^{104}$}Te (factors of 6.9 and 4.0), whereas the pocket then favors \mbox{$^{212}$}Po (15.6 and 29.5). For the free-size cluster the pocket raises the formation probability by a factor of 5.7 in \mbox{$^{212}$}Po but only 1.6 in \mbox{$^{104}$}Te, whereas for the shell-size cluster it acts mainly by aligning the phases of the oscillator components.}

\textit{Summary.}---The superallowed $\alpha$ decay of $^{104}$Te and
the benchmark decay of $^{212}$Po have been described
within a multistep shell model built from like-nucleon pairs,
$pn$ coupling, and a Gaussian surface pocket representing quartet
correlations. \hlminor{The valence interactions are used without modification in the complete valence space, and the
depth of the pocket, common to both nuclei, is adjusted to the measured half-lives. Both measured half-lives are well reproduced, and the formation-probability ratio is \mbox{$W_\alpha=12.2$}, compared with \mbox{$W_\alpha^{\rm exp}=11.7$}.}
The $pn$ interaction induces stronger configuration mixing at
$N\simeq Z$ than in the Pb region, and \hlminor{its enhancement of the decay width is larger in \mbox{$^{104}$}Te than in \mbox{$^{212}$}Po by a factor of 1.7--1.9, a result that is insensitive to the radius and diffuseness of the potentials and reflects the large spatial overlap of protons and neutrons occupying the same orbitals above \mbox{$^{100}$}Sn. The quartet correlations, represented by the surface pocket, enhance the decay width by a factor of 8.8 in \mbox{$^{104}$}Te and 4.0 in \mbox{$^{212}$}Po. For the shell-size cluster the enhancement by the pocket is also larger in \mbox{$^{104}$}Te than in \mbox{$^{212}$}Po, by a factor of 2.2, whereas for the free-size cluster it is larger in \mbox{$^{212}$}Po by a factor of 1.9.} \hlmajor{The reversal may be attributed to the pocket acting on the shell-size cluster mainly by aligning the phases of the oscillator components, whereas for the free-size cluster it raises the formation probability itself. The c.m. recoil factor shortens the half-lives by factors of 2.1 and 1.7 and, being larger for the lighter system, raises \mbox{$W_\alpha$} from 12.2 to 15.8. In view of these dependences on the cluster size and the recoil, a microscopic derivation of the surface pocket from the four-body correlations it represents remains an important task for future work.}\looseness=-1

\begin{acknowledgments}
This work is supported by the National Natural Science Foundation of China
(Grants No.~12075121 and No.~12675157).
\end{acknowledgments}

\bibliography{quartet_letter}

@article{Dean2003,
  author  = {Dean, D. J. and Hjorth-Jensen, M.},
  title   = {Pairing in nuclear systems: from neutron stars to finite nuclei},
  journal = {Rev. Mod. Phys.},
  volume  = {75},
  pages   = {607},
  year    = {2003},
  doi     = {10.1103/RevModPhys.75.607}
}

@article{Frauendorf2014,
  author  = {Frauendorf, S. and Macchiavelli, A. O.},
  title   = {Overview of neutron--proton pairing},
  journal = {Prog. Part. Nucl. Phys.},
  volume  = {78},
  pages   = {24},
  year    = {2014},
  doi     = {10.1016/j.ppnp.2014.07.001}
}

@article{Qi2019,
  author  = {Qi, C. and Liotta, R. J. and Wyss, R.},
  title   = {Recent developments in radioactive charged-particle emissions and related phenomena},
  journal = {Prog. Part. Nucl. Phys.},
  volume  = {105},
  pages   = {214},
  year    = {2019},
  doi     = {10.1016/j.ppnp.2018.11.003}
}

@article{Gamow1928,
  author  = {Gamow, G.},
  title   = {Zur Quantentheorie des Atomkernes},
  journal = {Z. Phys.},
  volume  = {51},
  pages   = {204},
  year    = {1928},
  doi     = {10.1007/BF01343196}
}

@article{Lovas1998,
  author  = {Lovas, R. G. and Liotta, R. J. and Insolia, A. and Varga, K. and Delion, D. S.},
  title   = {Microscopic theory of cluster radioactivity},
  journal = {Phys. Rep.},
  volume  = {294},
  pages   = {265},
  year    = {1998},
  doi     = {10.1016/S0370-1573(97)00049-5}
}

@article{Qi2009,
  author  = {Qi, C. and Xu, F. R. and Liotta, R. J. and Wyss, R.},
  title   = {Universal decay law in charged-particle emission and exotic cluster radioactivity},
  journal = {Phys. Rev. Lett.},
  volume  = {103},
  pages   = {072501},
  year    = {2009},
  doi     = {10.1103/PhysRevLett.103.072501}
}

@article{Andreyev2013,
  author  = {Andreyev, A. N. and others},
  title   = {Signatures of the {$Z=82$} shell closure in {$\alpha$}-decay process},
  journal = {Phys. Rev. Lett.},
  volume  = {110},
  pages   = {242502},
  year    = {2013},
  doi     = {10.1103/PhysRevLett.110.242502}
}

@article{Cieplicka2016,
  author  = {Cieplicka-Ory{\'n}czak, N. and others},
  title   = {Approaching complete low-spin spectroscopy of {$^{210}$Bi} with a cold-neutron capture reaction},
  journal = {Phys. Rev. C},
  volume  = {93},
  pages   = {054302},
  year    = {2016},
  doi     = {10.1103/PhysRevC.93.054302}
}

@article{Astier2010,
  author  = {Astier, A. and Petkov, P. and Porquet, M.-G. and Delion, D. S. and Schuck, P.},
  title   = {Novel manifestation of {$\alpha$}-clustering structures: New ``{$\alpha$}+{$^{208}$Pb}'' states in {$^{212}$Po} revealed by their enhanced {$E1$} decays},
  journal = {Phys. Rev. Lett.},
  volume  = {104},
  pages   = {042701},
  year    = {2010},
  doi     = {10.1103/PhysRevLett.104.042701}
}

@article{ZhangRoyer2008,
  author  = {Zhang, H. F. and Royer, G.},
  title   = {{$\alpha$} particle preformation in heavy nuclei and penetration probability},
  journal = {Phys. Rev. C},
  volume  = {77},
  pages   = {054318},
  year    = {2008},
  doi     = {10.1103/PhysRevC.77.054318}
}

@article{Deng2022,
  author  = {Deng, J.-G. and Zhang, H.-F. and Sun, X.-D.},
  title   = {New behaviors of {$\alpha$}-particle preformation factors near doubly magic {$^{100}$Sn}},
  journal = {Chin. Phys. C},
  volume  = {46},
  pages   = {061001},
  year    = {2022},
  doi     = {10.1088/1674-1137/ac5a9f}
}

@article{Zhang2021,
  author  = {Zhang, Z. Y. and others},
  title   = {New {$\alpha$}-emitting isotope {$^{214}$U} and abnormal enhancement of {$\alpha$}-particle clustering in lightest uranium isotopes},
  journal = {Phys. Rev. Lett.},
  volume  = {126},
  pages   = {152502},
  year    = {2021},
  doi     = {10.1103/PhysRevLett.126.152502}
}

@article{Cederwall2011,
  author  = {Cederwall, B. and others},
  title   = {Evidence for a spin-aligned neutron--proton paired phase from the level structure of {$^{92}$Pd}},
  journal = {Nature},
  volume  = {469},
  pages   = {68},
  year    = {2011},
  doi     = {10.1038/nature09644}
}

@article{Cederwall2020,
  author  = {Cederwall, B. and others},
  title   = {Isospin properties of nuclear pair correlations from the level structure of the self-conjugate nucleus {$^{88}$Ru}},
  journal = {Phys. Rev. Lett.},
  volume  = {124},
  pages   = {062501},
  year    = {2020},
  doi     = {10.1103/PhysRevLett.124.062501}
}

@article{Cox2026,
  author  = {Cox, I. and others},
  title   = {Direct observation of the superallowed {$\alpha$}-decay of {$^{104}$Te}},
  journal = {Nature},
  volume  = {654},
  pages   = {52},
  year    = {2026},
  doi     = {10.1038/s41586-026-10581-w}
}

@article{Macfarlane1965,
  author  = {Macfarlane, R. D. and Siivola, A.},
  title   = {New region of alpha radioactivity},
  journal = {Phys. Rev. Lett.},
  volume  = {14},
  pages   = {114},
  year    = {1965},
  doi     = {10.1103/PhysRevLett.14.114}
}

@article{Auranen2018,
  author  = {Auranen, K. and others},
  title   = {Superallowed {$\alpha$} decay to doubly magic {$^{100}$Sn}},
  journal = {Phys. Rev. Lett.},
  volume  = {121},
  pages   = {182501},
  year    = {2018},
  doi     = {10.1103/PhysRevLett.121.182501}
}

@article{Varga1992,
  author  = {Varga, K. and Lovas, R. G. and Liotta, R. J.},
  title   = {Absolute alpha decay width of {$^{212}$Po} in a combined shell and cluster model},
  journal = {Phys. Rev. Lett.},
  volume  = {69},
  pages   = {37},
  year    = {1992},
  doi     = {10.1103/PhysRevLett.69.37}
}

@article{Patial2016,
  author  = {Patial, M. and Liotta, R. J. and Wyss, R.},
  title   = {Microscopic description of superallowed {$\alpha$}-decay transitions},
  journal = {Phys. Rev. C},
  volume  = {93},
  pages   = {054326},
  year    = {2016},
  doi     = {10.1103/PhysRevC.93.054326}
}

@article{Baran2016,
  author  = {Baran, V. V. and Delion, D. S.},
  title   = {Proton-neutron versus {$\alpha$}-like correlations above {$^{100}$Sn}},
  journal = {Phys. Rev. C},
  volume  = {94},
  pages   = {034319},
  year    = {2016},
  doi     = {10.1103/PhysRevC.94.034319}
}

@article{Delion2013,
  author  = {Delion, D. S. and Liotta, R. J.},
  title   = {Shell-model representation to describe {$\alpha$} emission},
  journal = {Phys. Rev. C},
  volume  = {87},
  pages   = {041302(R)},
  year    = {2013},
  doi     = {10.1103/PhysRevC.87.041302}
}

@misc{Pencu2026,
  author        = {Pencu, S. A. and Delion, D. S.},
  title         = {Quartet structure above {$^{100}$Sn} and {$^{132}$Sn} doubly magic isotopes},
  year          = {2026},
  eprint        = {2606.29283},
  archivePrefix = {arXiv},
  primaryClass  = {nucl-th}
}

@article{Liotta1982,
  author  = {Liotta, R. J. and Pomar, C.},
  title   = {A graphical procedure to evaluate the many-body shell-model equations},
  journal = {Nucl. Phys. A},
  volume  = {382},
  pages   = {1},
  year    = {1982}
}

@article{Brown2005,
  author  = {Brown, B. A. and Stone, N. J. and Stone, J. R. and Towner, I. S. and Hjorth-Jensen, M.},
  title   = {Magnetic moments of the {$2^+_1$} states around {$^{132}$Sn}},
  journal = {Phys. Rev. C},
  volume  = {71},
  pages   = {044317},
  year    = {2005},
  doi     = {10.1103/PhysRevC.71.044317}
}

@article{Herling1972,
  author  = {Herling, G. H. and Kuo, T. T. S.},
  title   = {Two-particle states in {$^{210}$Pb}, {$^{210}$Bi} and {$^{210}$Po} with realistic forces},
  journal = {Nucl. Phys. A},
  volume  = {181},
  pages   = {113},
  year    = {1972},
  doi     = {10.1016/0375-9474(72)90905-0}
}

@article{LaneThomas1958,
  author  = {Lane, A. M. and Thomas, R. G.},
  title   = {{$R$}-matrix theory of nuclear reactions},
  journal = {Rev. Mod. Phys.},
  volume  = {30},
  pages   = {257},
  year    = {1958},
  doi     = {10.1103/RevModPhys.30.257}
}

@article{Rasmussen1959,
  author  = {Rasmussen, J. O.},
  title   = {Alpha-decay barrier penetrabilities with an exponential nuclear potential: Even-even nuclei},
  journal = {Phys. Rev.},
  volume  = {113},
  pages   = {1593},
  year    = {1959},
  doi     = {10.1103/PhysRev.113.1593}
}

@article{AME2020,
  author  = {Wang, M. and Huang, W. J. and Kondev, F. G. and Audi, G. and Naimi, S.},
  title   = {The {AME} 2020 atomic mass evaluation ({II}). {Tables}, graphs and references},
  journal = {Chin. Phys. C},
  volume  = {45},
  pages   = {030003},
  year    = {2021},
  doi     = {10.1088/1674-1137/abddaf}
}

@article{NUBASE2020,
  author  = {Kondev, F. G. and Wang, M. and Huang, W. J. and Naimi, S. and Audi, G.},
  title   = {The {NUBASE2020} evaluation of nuclear physics properties},
  journal = {Chin. Phys. C},
  volume  = {45},
  pages   = {030001},
  year    = {2021},
  doi     = {10.1088/1674-1137/abddae}
}

@article{Lipoglavsek1998,
  author  = {Lipoglav{\v s}ek, M. and others},
  title   = {{$E2$} polarization charge in {$^{102}$Sn}},
  journal = {Phys. Lett. B},
  volume  = {440},
  pages   = {246},
  year    = {1998}
}

@article{Hinke2012,
  author  = {Hinke, C. B. and B{\"o}hmer, M. and Boutachkov, P. and Faestermann, T. and Geissel, H. and Gerl, J. and Gernh{\"a}user, R. and G{\'o}rska, M. and Gottardo, A. and Grawe, H. and others},
  title   = {Superallowed {Gamow}--{Teller} decay of the doubly magic nucleus {$^{100}$Sn}},
  journal = {Nature},
  volume  = {486},
  pages   = {341},
  year    = {2012},
  doi     = {10.1038/nature11116}
}

@article{Brenner1990,
  author  = {Brenner, D. S. and Wesselborg, C. and Casten, R. F. and Warner, D. D. and Zhang, J.-Y.},
  title   = {Empirical p-n interactions: global trends, configuration sensitivity and {$N$}={$Z$} enhancements},
  journal = {Phys. Lett. B},
  volume  = {243},
  pages   = {1},
  year    = {1990},
  doi     = {10.1016/0370-2693(90)90945-3}
}

@article{Satula1997,
  author  = {Satu{\l}a, W. and Dean, D. J. and Gary, J. and Mizutori, S. and Nazarewicz, W.},
  title   = {On the origin of the {Wigner} energy},
  journal = {Phys. Lett. B},
  volume  = {407},
  pages   = {103},
  year    = {1997},
  doi     = {10.1016/S0370-2693(97)00711-9}
}

@article{Cakirli2005,
  author  = {Cakirli, R. B. and Brenner, D. S. and Casten, R. F. and Millman, E. A.},
  title   = {Proton-Neutron Interactions and the New Atomic Masses},
  journal = {Phys. Rev. Lett.},
  volume  = {94},
  pages   = {092501},
  year    = {2005},
  doi     = {10.1103/PhysRevLett.94.092501}
}

@article{Trivedi2012,
  author  = {Trivedi, T. and Srivastava, P. C. and Negi, D. and Mehrotra, I.},
  title   = {Shell model description of {$^{102-108}$Sn} isotopes},
  journal = {Int. J. Mod. Phys. E},
  volume  = {21},
  pages   = {1250049},
  year    = {2012},
  doi     = {10.1142/S0218301312500498}
}

@article{Warburton1991,
  author  = {Warburton, E. K. and Brown, B. A.},
  title   = {Appraisal of the {Kuo}--{Herling} shell-model interaction and application to {$A=210$--$212$} nuclei},
  journal = {Phys. Rev. C},
  volume  = {43},
  pages   = {602},
  year    = {1991},
  doi     = {10.1103/PhysRevC.43.602}
}

@article{Coraggio1999,
  author  = {Coraggio, L. and Covello, A. and Gargano, A. and Itaco, N. and Kuo, T. T. S.},
  title   = {Bonn potential and shell-model calculations for {$N=126$} isotones},
  journal = {Phys. Rev. C},
  volume  = {60},
  pages   = {064306},
  year    = {1999},
  doi     = {10.1103/PhysRevC.60.064306}
}

@article{Nickel2025,
  author        = {Nickel, C. M. and Werner, V. and Rainovski, G. and John, P. R. and others},
  title         = {Revised {$B(E2;2^+_1\to 0^+_1)$} value in the semi-magic nucleus {$^{210}$Pb}},
  journal       = {Phys. Rev. C},
  volume        = {113},
  pages         = {014329},
  year          = {2026},
  doi           = {10.1103/2jx6-68tc},
  eprint        = {2506.11316},
  archivePrefix = {arXiv},
  primaryClass  = {nucl-ex}
}

@article{Ropke2014,
  author  = {R{\"o}pke, G. and Schuck, P. and Zhou, Bo and Funaki, Y. and Horiuchi, H. and Ren, Zhongzhou and Tohsaki, A. and Xu, Chang and Yamada, T.},
  title   = {Nuclear clusters bound to doubly magic nuclei: The case of {$^{212}$Po}},
  journal = {Phys. Rev. C},
  volume  = {90},
  pages   = {034304},
  year    = {2014},
  doi     = {10.1103/PhysRevC.90.034304}
}

@article{Xu2016,
  author  = {Xu, Chang and Ren, Zhongzhou and R{\"o}pke, G. and Schuck, P. and Funaki, Y. and Horiuchi, H. and Tohsaki, A. and Yamada, T. and Zhou, Bo},
  title   = {{$\alpha$}-decay width of {$^{212}$Po} from a quartetting wave function approach},
  journal = {Phys. Rev. C},
  volume  = {93},
  pages   = {011306(R)},
  year    = {2016},
  doi     = {10.1103/PhysRevC.93.011306}
}

@article{Yang2020,
  author  = {Yang, Shuo and Xu, Chang and R{\"o}pke, G. and Schuck, P. and Ren, Zhongzhou and Funaki, Y. and Horiuchi, H. and Tohsaki, A. and Yamada, T. and Zhou, Bo},
  title   = {{$\alpha$} decay to a doubly magic core in the quartetting wave function approach},
  journal = {Phys. Rev. C},
  volume  = {101},
  pages   = {024316},
  year    = {2020},
  doi     = {10.1103/PhysRevC.101.024316}
}

@article{Cwiok1987,
  author = {{\'C}wiok, S. and Dudek, J. and Nazarewicz, W. and Skalski, J. and Werner, T.},
  title = {Single-particle energies, wave functions, quadrupole moments and g-factors in an axially deformed {W}oods-{S}axon potential with applications to the two-centre-type nuclear problems},
  journal = {Comput. Phys. Commun.},
  volume = {46},
  pages = {379},
  year = {1987},
  doi = {10.1016/0010-4655(87)90093-2}
}

@article{Ichimura1973,
  author = {Ichimura, M. and Arima, A. and Halbert, E. C. and Terasawa, T.},
  title = {Alpha-particle spectroscopic amplitudes and the {SU}(3) model},
  journal = {Nucl. Phys. A},
  volume = {204},
  pages = {225},
  year = {1973},
  doi = {10.1016/0375-9474(73)90272-8}
}

@article{Tonozuka1979,
  author = {Tonozuka, I. and Arima, A.},
  title = {Surface $\alpha$-clustering and $\alpha$-decays of $^{212}${P}o},
  journal = {Nucl. Phys. A},
  volume = {323},
  pages = {45},
  year = {1979},
  doi = {10.1016/0375-9474(79)90415-9}
}

@article{Nolte1987,
  author = {Nolte, M. and Machner, H. and Bojowald, J.},
  title = {Global optical potential for $\alpha$ particles with energies above 80 {MeV}},
  journal = {Phys. Rev. C},
  volume = {36},
  pages = {1312--1316},
  year = {1987},
  doi = {10.1103/PhysRevC.36.1312}
}

@article{McFadden1966,
  author = {McFadden, L. and Satchler, G. R.},
  title = {Optical-model analysis of the scattering of 24.7 {MeV} alpha particles},
  journal = {Nucl. Phys.},
  volume = {84},
  pages = {177--200},
  year = {1966},
  doi = {10.1016/0029-5582(66)90441-X}
}

@article{Mang1960,
  author  = {Mang, H. J.},
  title   = {Calculation of {$\alpha$}-transition probabilities},
  journal = {Phys. Rev.},
  volume  = {119},
  pages   = {1069},
  year    = {1960},
  doi     = {10.1103/PhysRev.119.1069}
}

@misc{Schwierz2007,
  author = {Schwierz, N. and Wiedenh{\"o}ver, I. and Volya, A.},
  title = {Parameterization of the {W}oods--{S}axon potential for shell-model calculations},
  year = {2007},
  eprint = {0709.3525},
  archivePrefix = {arXiv}
}

\end{document}